\documentclass{article}

\usepackage{microtype}
\usepackage{graphicx}
\usepackage{subfigure}
\usepackage{booktabs}
\usepackage{xurl}
\usepackage{hyperref}

\usepackage[accepted]{mlsys2025}

\usepackage{amsmath}
\usepackage{algorithm}
\usepackage{algorithmic}
\usepackage{subcaption}
\usepackage{enumitem}

\definecolor{kimiacolor}{RGB}{46, 105, 170}
\definecolor{suvinaycolor}{RGB}{49, 130, 105}
\definecolor{mohammadcolor}{RGB}{145, 90, 150}

\usepackage{xspace}

\newcommand{\smart}{\textsc{SMART}\xspace}
\newcommand{\system}{SMART-Sharding\xspace}
\newcommand{\strategy}{conventional\xspace}
\newcommand{\Strategy}{Conventional\xspace}

\renewcommand{\algorithmicrequire}{\textbf{Input:}}
\renewcommand{\algorithmicensure}{\textbf{Output:}}

\newcommand{\figref}[1]{Figure~\ref{#1}}

\newcommand{\eqnref}[1]{Equation~\ref{#1}}

\usepackage[
    all=normal,
    paragraphs=tight,
    floats=tight
]{savetrees}

\mlsystitlerunning{
SMART-Sharding: Scaling per-tensor sharding search in LLM training with symbolic dynamic programming
}

\hypersetup{
    pdfsubject={Preprint},
    pdftitle={SMART-Sharding: Scaling Per-tensor Sharding Search in LLM Training with Symbolic Dynamic Programming},
    pdfauthor={Kimia Noorbakhsh, Samuel Kushnir, Kavya Sreedhar, Suvinay Subramanian, Mohammad Alizadeh}
}

\providecommand{\defnum}[2]{\expandafter\def\csname num@#1\endcsname{#2}}
\providecommand{\N}[1]{\ifcsname num@#1\endcsname\csname num@#1\endcsname\else\errmessage{Undefined number '#1'}\fi}
\defnum{allStudiesBothFeasible}{141}
\defnum{allStudiesOursFaster}{120}
\defnum{allStudiesOursOnly}{169}
\defnum{buildOne}{0.6}
\defnum{buildPerPoint}{2.2}
\defnum{buildPerPointPct}{2.3}
\defnum{buildThree}{206}
\defnum{buildTwo}{3.4}
\defnum{caseOneBlocks}{52.5}
\defnum{caseOneGathers}{58.4}
\defnum{caseOneOurs}{58.4}
\defnum{caseOneSpeedup}{1.71}
\defnum{caseOneStratGathers}{12.9}
\defnum{caseOneZdp}{102.8}
\defnum{caseTwoFits}{5}
\defnum{caseTwoOurs}{75.4}
\defnum{caseTwoOursMoE}{45.9}
\defnum{caseTwoSpeedup}{1.33}
\defnum{caseTwoStratHere}{102.4}
\defnum{caseTwoStratMoE}{91.8}
\defnum{expertsChipsOursMax}{256}
\defnum{expertsChipsStratMax}{32}
\defnum{expertsFeasibleOurs}{25}
\defnum{expertsFeasibleStratMax}{13}
\defnum{expertsFeasibleStratMin}{8}
\defnum{expertsSpeedupMax}{1.39}
\defnum{expertsSpeedupMin}{1.13}
\defnum{frontierTriples}{11.2}
\defnum{plansOne}{$2.8\times10^{11}$}
\defnum{plansThree}{$2.1\times10^{34}$}
\defnum{plansTwo}{$7.6\times10^{22}$}
\defnum{pointsThree}{247}
\defnum{rowsOne}{363}
\defnum{rowsThree}{677,385}
\defnum{rowsTwo}{14,319}
\defnum{scaleBothFeasible}{60}
\defnum{scaleMeshSpeedupMax}{5.9}
\defnum{scaleMeshSpeedupMedian}{1.38}
\defnum{scaleOursFaster}{47}
\defnum{scaleOursFeasible}{110}
\defnum{scaleOursOnly}{50}
\defnum{scalePointsThree}{95}
\defnum{scaleSpeedupMax}{1.78}
\defnum{scaleSpeedupMedian}{1.33}
\defnum{scaleSpeedupMin}{1.22}
\defnum{scaleSpeedupS2}{1.78}
\defnum{scaleSpeedupS3}{1.22}
\defnum{scaleStratFailDivisibility}{43}
\defnum{scaleStratFailMemory}{32}
\defnum{scaleStratInfeasible}{75}
\defnum{scaleStratSlowdownS2}{3.6}
\defnum{scaleTies}{13}
\defnum{solveThree}{92}
\defnum{sweepsBothFeasible}{93}
\defnum{sweepsOursFaster}{83}
\defnum{sweepsOursOnly}{132}
\defnum{tuplesOne}{1,085}
\defnum{tuplesThree}{17,775,875}
\defnum{tuplesTwo}{125,375}
\defnum{widthFeasibleOurs}{25}
\defnum{widthFeasibleStratMax}{12}
\defnum{widthFeasibleStratMin}{10}
\defnum{widthSpeedupDiv4}{1.22}
\defnum{widthSpeedupFourD}{1.02}
\defnum{widthSpeedupMax}{1.27}
\defnum{widthSpeedupMin}{1.02}
\defnum{widthSpeedupTwoD}{1.12}

\begin{document}
\raggedbottom

\twocolumn[

\mlsystitle{SMART-Sharding: Scaling per-tensor sharding search in LLM training with symbolic dynamic programming}


\begin{mlsysauthorlist}
\mlsysauthor{Kimia Noorbakhsh}{mit}
\mlsysauthor{Samuel Kushnir}{deepmind}
\mlsysauthor{Kavya Sreedhar}{google}
\mlsysauthor{Suvinay Subramanian}{deepmind}
\mlsysauthor{Mohammad Alizadeh}{mit}
\end{mlsysauthorlist}

\mlsysaffiliation{mit}{MIT}
\mlsysaffiliation{deepmind}{Google DeepMind}
\mlsysaffiliation{google}{Google}

\begin{center}
\textsuperscript{1} MIT \qquad
\textsuperscript{2} Google DeepMind \qquad
\textsuperscript{3} Google
\end{center}

\mlsyskeywords{
Distributed Training,
Sharding Optimization,
Symbolic Cost Modeling,
Dynamic Programming,
Large Language Models
}

\vskip 0.2in

\begin{abstract}
Distributed training of frontier large language models partitions weights and activations across thousands of chips, with sharding decisions dictating communication costs and training efficiency under strict memory limits. Conventional frameworks bind network axes to static parallelism roles (e.g., FSDP, TP, EP) across a layer, excluding potentially faster partitioning strategies. We present \system, an automated framework that makes cluster-scale per-tensor sharding search tractable. \system compiles local roofline formulas into reusable symbolic cost tables and executes memory-aware dynamic programming to find the minimum-time feasible plan without enumerating complete plans. On a modeled 32,768-chip TPU cluster, \system builds these cost tables once in \N{buildThree} seconds, then searches \N{plansThree} candidates per 3D-torus topology in a median of \N{solveThree} seconds on CPUs. Across five frontier MoE models, it achieves predicted per-layer speedups of \N{scaleSpeedupMin}--\N{scaleSpeedupMax}$\times$ over the best conventional strategies and identifies feasible plans on topologies where conventional approaches fail.

\end{abstract}

]


\section{Introduction}
\label{sec:introduction}

\begin{figure*}[t]
\centering
\includegraphics[width=0.9\textwidth]{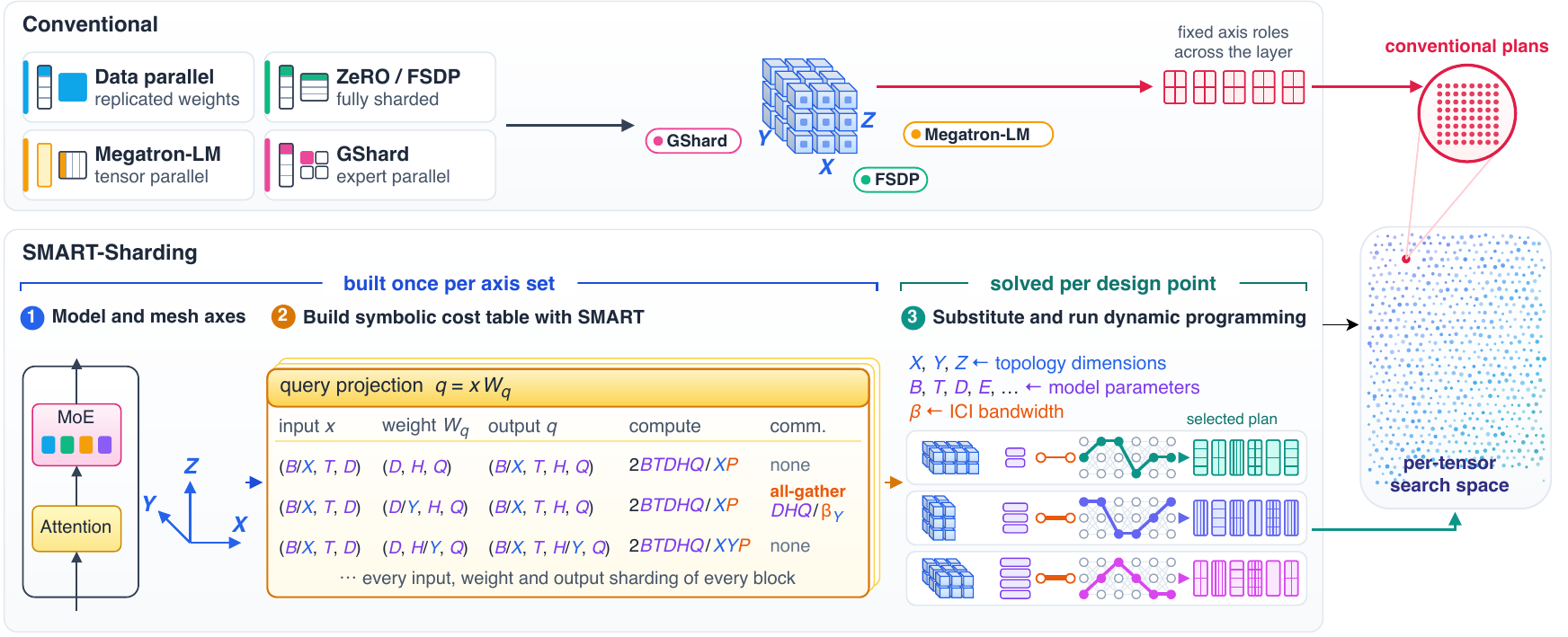}
\caption{Overview of \system. \Strategy strategies cover a restricted set of plans. \system builds a reusable symbolic cost table and uses dynamic programming to search per-tensor plans.}
\label{fig:overview}
\end{figure*}

Training large language models (LLMs) requires distributing their weight and activation tensors across thousands of chips. A \emph{sharding plan} specifies which tensor dimensions, such as batch or model dimension, are sharded (partitioned) across chips and where data is replicated. These choices determine communication costs, per-chip memory requirements, and ultimately training efficiency. In practice, plans often combine established strategies such as data parallelism, FSDP~\cite{rajbhandari2020zero,zhao2023pytorch}, tensor parallelism~\cite{shoeybi2019megatron}, sequence parallelism~\cite{li2023sequence,korthikanti2023reducing}, and expert parallelism~\cite{lepikhin2020gshard}. The sharding plan assigns these strategies to specific subsets of chips in the topology~\cite{madmax}. For example, on a 3D torus with ring axes $X$, $Y$, and $Z$ ~\cite{jouppi2023tpu}, a plan may use $X$ for data parallelism and the ($Y,Z$) plane for tensor parallelism.

\Strategy sharding plans typically do not modify the sharding strategy assigned to a group of chips through a layer since such plans empirically achieve competitive performance, and the search space of all possible options is large (\N{plansThree} candidate plans for one MoE transformer layer on a 3D torus, \S\ref{eval:search-cost}). For example, it is not permitted to use the $X$ axis in a torus for data parallelism in the attention operations, and use it for tensor parallelism in the MoE operations (\S\ref{preliminaries:strategy-based}). This restriction, however, rules out many possible plans. Our work, \system, shows that plans that assign shardings at a per-tensor granularity can significantly reduce step time compared with \strategy plans. For instance, consider a \strategy plan that spends most of the layer time exchanging activations over a tensor-parallel axis. \system gives that axis two jobs: it splits activations by batch, so none cross it, and weights by attention heads. Since weights do not depend on the data, chips fetch the missing slices ahead of time. FSDP cannot do this here, because it splits weights only along the model dimension, which the other axes already shard (\S\ref{preliminaries:case}, \S\ref{eval:case-studies}).

Searching over plans that assign different shardings to different tensors is challenging. The number of plans grows as the product of the sharding choices for all tensors. These choices are also interdependent: a tensor's sharding affects the communication required by subsequent computations, so locally favorable choices need not produce the best plan. Moreover, the search must be repeated as model, hardware parameters, and the network topology change.

We present \system, a new search algorithm that makes search over tensor-level shardings practical through symbolic cost modeling and dynamic programming. We build on \smart~\cite{kushnir2026design}, which represents a transformer layer as a sequence of operations, or \emph{blocks}, and expresses their computation, communication, and memory-traffic costs symbolically. \system constructs a symbolic cost table per block, which provides a formula for the roofline execution time of the block for every candidate combination of the block's tensor shardings. These tables are constructed once for a given model architecture and topology (e.g., 3D torus). The variables in SMART's formulas include topology dimensions (e.g. number of chips along $X$, $Y$, and $Z$), model parameters (e.g., batch size, sequence length, etc.), and hardware parameters (e.g., link bandwidth). To determine the optimal sharding for a specific {\em design point}, \system substitutes the values of the parameters, and executes a dynamic programming algorithm on top of the resulting numeric tables to minimize the total cost (sum of block costs) of the layer.

\system supports enforcing chip memory constraints and optimizing training with weight prefetching. These are challenging to handle in a standard dynamic programming formulation, since they cannot be captured by a single additive cost function. \system instead operates over three cost metrics: (i) the roofline time, (ii) per-chip memory usage, and (iii) the weight prefetch time. The dynamic programming algorithm maintains a Pareto frontier of solutions across these three costs,  and updates the frontier with every block's sharding decision. Upon termination, it returns the best sharding plan that satisfies the memory constraints among the plans on the Pareto frontier. \figref{fig:overview} compares the \strategy and \system's full per-tensor search spaces and illustrates the symbolic table and dynamic program.

We evaluate \system for two use cases: (i) finding both the optimal sharding plan and topology configuration for a given model and chip count, (ii) co-designing model parameters and sharding for efficient training.  We evaluate five synthetic, frontier-scale mixture-of-experts (MoE) models inspired by GPT-OSS~\cite{agarwal2025gptoss} architecture on a modeled pod of 32,768 Ironwood-like chips with 27 torus configurations of one to three axes. Our main findings are:
\begin{enumerate}[nosep]
    \item \textbf{Exact search over tensor-level shardings is practical and necessary.}
    On 3D torus topologies, \system finds the minimum-time feasible plan under the cost model among \N{plansThree} candidates in \N{solveThree}~s per design point (median)\footnote{Measured on 128 AMD EPYC CPU cores.}, after a one-time \N{buildThree}~s build of the symbolic cost table shared by all models; the \strategy search covers only 64 of these candidates. Across the five models and 27 topology configurations, a \strategy plan is feasible at only \N{scaleBothFeasible} of the \N{scaleOursFeasible} design points that admit a feasible plan, and optimal at only \N{scaleTies}.

    \item \textbf{Searching beyond \strategy plans improves performance.}
    Across the five models, \system's plans are \N{scaleSpeedupMin}--\N{scaleSpeedupMax}$\times$ faster per-layer than the best feasible \strategy plans, each method at its best topology configuration. Compared with \strategy plans, we find that letting one axis shard the attention activations by batch and the attention weights by head, and sharding the experts over multiple axes, achieves higher training performance (\S\ref{eval:case-studies}).
    \item \textbf{Model parameters bound the gains from sharding.}
    Varying the number of experts and the expert width at a fixed active parameter count, \system's plan is faster than the best \strategy plan at every point, by \N{expertsSpeedupMin}--\N{expertsSpeedupMax}$\times$ and \N{widthSpeedupMin}--\N{widthSpeedupMax}$\times$ respectively. The speedup shrinks to \N{widthSpeedupFourD}$\times$ at the widest experts, where even the minimum-time plan is bound by gathering the expert weights.
\end{enumerate}
\section{Preliminaries}
\label{preliminaries}

\begin{figure*}[t]
\centering
\includegraphics[width=\textwidth]{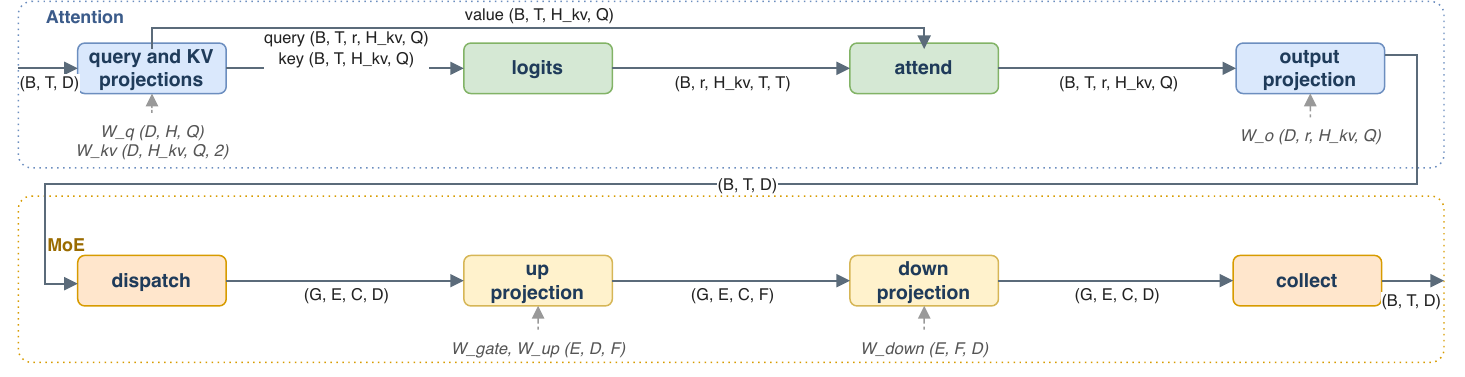}
\caption{Transformer layer based on the GPT-OSS architecture, consisting of grouped-query attention and mixture of experts (MoE). Tensor shapes are annotated; Dispatch and Collect denote MoE all-to-all operations.}
\label{fig:layer}
\end{figure*}

\subsection{TPU systems}
\label{sec:tpu-systems}
TPUs can be used for training and serving frontier AI models. Google trained Gemini~2.5 across multiple 8{,}960-chip TPU~v5p pods~\citep{jouppi2026tpu,gemini2025}, while Apple pre-trained its server foundation model on 8{,}192 TPU~v4 chips~\citep{apple2024afm}. Anthropic trains and serves Claude on TPUs alongside other platforms, and is planning to expand access to up to one million TPUs~\citep{anthropic2025tpus}. Meta deployed TPU-based serving in production for models including Muse Spark Open~\citep{sglang2026torchtpu}. High-end TPU pods have grown from 256 chips in TPU~v2 to 9{,}216 in Ironwood~\citep{jouppi2026tpu}. Large TPU pods connect thousands of chips through a 3D torus~\citep{jouppi2023tpu,jouppi2026tpu}. We focus on efficient parallelization for large-scale AI workloads on these torus-connected systems.

\subsection{Definitions}
\label{preliminaries:definitions}
In this paper, a \emph{mesh} is a torus of chips, and each of its ring directions is a \emph{mesh axis}. Its topology configuration, or \emph{mesh shape}, specifies the number of chips along each axis. We write $A$ for the axis set and $\tau$ for the mesh shape. For example, with $A = \{X, Y, Z\}$, the shape $\tau = 128\times32\times8$ specifies 128 chips along $X$, 32 along $Y$, and 8 along $Z$.

\figref{fig:layer} shows a transformer layer from the GPT-OSS architecture we model in our experiments\footnote{\figref{fig:layer} draws the query and key-value blocks as one box, and a reshape splits the query output's $H$ into $(r, H_{kv})$.}. We write $B$, $T$, and $D$ for the batch size, sequence length, and model dimension. For attention, $H$ and $H_{kv}$ are the numbers of query and key-value heads, $Q$ is the head dimension, and $r = H/H_{kv}$. For the MoE layer, $E$ is the number of experts, $F$ is the expert width (the FFN dimension of one expert), $G$ is the number of token groups, and $C$ is the number of slots per expert in a group.

\subsection{Cost model}
\label{preliminaries:cost-model}

We build on \smart~\cite{kushnir2026design}, a symbolic performance model that represents operators as einsums. \smart compiles a transformer layer's forward pass into an ordered sequence of blocks $b_0, \dots, b_{n-1}$, one per operator. In its fast analytical mode, it estimates each block's roofline time~\cite{roofline} as the maximum of its compute time, high-bandwidth memory (HBM) time, and inter-chip interconnect (ICI) communication time on each mesh axis, and we assume these overlap perfectly. Each block time is a closed-form SymPy expression in the mesh shape, model and workload dimensions, and chip characteristics such as the ICI bandwidth.

\subsection{Shardings and plans}
\label{preliminaries:sharding-plan}

\textbf{Sharding.} A sharding $s$ of a tensor $t$ lists, for each dimension of $t$, the mesh axes that split it. Each axis splits at most one dimension. A tensor with $d$ dimensions therefore has $|S(t)| = (d+1)^{|A|}$ candidate shardings, where $S(t)$ denotes its set of shardings. In \smart, the shardings of an einsum's operands and output determine which collectives it requires. For example, consider the query projection in \figref{fig:layer}, $q = xW_q$, with $x$ of shape $(B, T, D)$ sharded $(B/X, T, D)$, and $W_q$ of shape $(D, H, Q)$. If $W_q$ is replicated, each chip has all the weights needed for its local batch shard, so the einsum requires no communication. If $W_q$ is sharded $(D/Y, H, Q)$, each chip has only part of the weights along $D$, while its local $x$ spans all of $D$. \smart therefore all-gathers $W_q$ over $Y$ before the einsum. If instead $W_q$ is sharded $(D, H/Y, Q)$ and $q$ is sharded $(B/X, T, H/Y, Q)$, each chip has all the weights needed to compute its own heads, so no communication is required.

\textbf{Sharding plan.} A sharding plan, or plan, assigns one sharding to every tensor of the layer. The block that
produces a tensor and every block that reads it see the same sharding. Let $C_k(s_{\mathrm{in}}, s_W, s_{\mathrm{out}})$ be the roofline time of $b_k$, where $s_{\mathrm{in}}$ collects the shardings of its activation inputs and $s_W$ is the sharding of its weight, if it has one. The cost of a plan is the sum of its block times:
\begin{equation}
  \mathrm{cost}(\text{plan}) = \sum_{k=0}^{n-1} C_k(s_{\mathrm{in}}, s_W, s_{\mathrm{out}}).
  \label{eq:plan-cost}
\end{equation}
Note that when a block needs a tensor in a different sharding from the one the plan assigns, the block pays for the collectives that convert it inside its own $C_k$, as with the all-gather of $W_q$ above.

\textbf{Weight prefetching.} Weights do not depend on activations, so their all-gathers can be issued early to overlap with earlier blocks' computation~\cite{zhao2023pytorch, scaling-book}. We split each block's time into $\hat C_k$, its roofline time excluding weight all-gathers, and $G_k$, the time of those all-gathers ($G_k = 0$ for blocks without weights). Assuming full overlap, the plan cost is
\begin{equation}
  \mathrm{cost}(\text{plan}) = \max\Bigl\{\sum_{k=0}^{n-1} \hat C_k,\ \sum_{k=0}^{n-1} G_k\Bigr\}.
  \label{eq:prefetch-cost}
\end{equation}
We first solve~\eqnref{eq:plan-cost} by dynamic programming in \S\ref{methods: dp}, then extend it to~\eqnref{eq:prefetch-cost}  in \S\ref{methods: prefetch}.

\subsection{\Strategy plans}
\label{preliminaries:strategy-based}

We refer to the plans that are commonly used in distributed training systems~\cite{shoeybi2019megatron, narayanan2021megatron, grattafiori2024llama} as \strategy plans. A \strategy plan assigns one parallelism role to each mesh axis, fixing which dimensions that axis shards in every tensor of \figref{fig:layer}. We consider four roles. With \emph{RDP} (replicated data parallelism), the axis shards the batch $B$ of the activations and replicates every weight. With \emph{FSDP}~\cite{rajbhandari2020zero, zhao2023pytorch}, it shards $B$ and the model dimension $D$ of every weight. With \emph{TP}~\cite{shoeybi2019megatron}, it shards the heads and expert width $F$ in both activations and weights, and $D$ in activations between blocks. With \emph{SP+EP}~\cite{li2023sequence}, it shards the sequence $T$ in attention, the experts $E$ in the MoE block, and $D$ in attention weights. For example, FSDP on $X$ with TP on $Y$ shards the layer input as $(B/X, T, D/Y)$ and $W_q$ as $(D/X, H/Y, Q)$. A role assigned to several axes shards over their product: FSDP on all three axes shards the batch and weights over the whole mesh. These four roles give $4^{|A|}$ \strategy plans, or 64 on three axes. Other per-tensor plans can be hand-crafted and tested empirically; \system searches this larger space systematically and efficiently.

\subsection{The case for tensor-level sharding plans}
\label{preliminaries:case}
Per-tensor plans use their extra freedom in two ways. First, a role couples a block's input and weight shardings. For example, in ~\figref{fig:layer}, TP on $Z$ shards $D$ of the layer input, so the query projection must all-gather its input over $Z$ before contracting over $D$. Suppose instead that $Z$ shards the batch of the input, $(B/Z, T, D)$, and the heads of $W_q$, $(D, H/Z, Q)$. The projection then needs no activation collective, only an all-gather of $W_q$ that can be prefetched. No role gives this pair: RDP shards the batch but replicates $W_q$, FSDP shards the batch and $D$ of $W_q$, and TP shards the heads of $W_q$ but also $D$ of the input. Second, a role applies to the whole layer. Only SP+EP shards the experts $E$, but it also shards the sequence $T$ in attention. Thus, none of the four roles shards the experts over an axis that shards the batch in attention. \S\ref{eval:case-studies} shows a plan that exploits each opportunity and what it saves.

\begin{table*}[t]
\centering
\caption{Three cost-table rows for $q=xW_q$ with $x$ sharded $(B/X,T,D)$. $P$ is the peak FLOP rate, $\beta_H$ the HBM bandwidth, and $\beta_Y$ the per-direction ICI bandwidth of $Y$; elements are 2 bytes.}
\label{tab:cost-rows}
\small
\begin{tabular}{@{}llccc@{}}
\toprule
& & \multicolumn{3}{c}{$C_k=\max(\text{compute},\ \text{HBM},\ \text{ICI})$} \\
\cmidrule(l){3-5}
$s_W$ & $s_{\mathrm{out}}$ & Compute & HBM & ICI on $Y$ \\
\midrule
$(D,H,Q)$ & $(B/X,T,H,Q)$
& $2BTDHQ/(XP)$ & $2(BTD/X+BTHQ/X+DHQ)/\beta_H$ & -- \\
$(D/Y,H,Q)$ & $(B/X,T,H,Q)$
& $2BTDHQ/(XP)$ & $2(BTD/X+BTHQ/X+DHQ)/\beta_H$ & $DHQ/\beta_Y$ \\
$(D,H/Y,Q)$ & $(B/X,T,H/Y,Q)$
& $2BTDHQ/(XYP)$ & $2(BTD/X+BTHQ/(XY)+DHQ/Y)/\beta_H$ & -- \\
\bottomrule
\end{tabular}
\end{table*}

\section{\system}
We first formulate the optimization problem (\S\ref{methods: problem-statement}). We then turn \smart's symbolic block costs into a symbolic cost table, built once per axis set and reused across design points (\S\ref{methods: cost-table}). Next, we show how a dynamic program over this table finds the minimum-time plan, first for the sum of block times (\S\ref{methods: dp}), then under the memory budget (\S\ref{methods: memory}) and with weight prefetching (\S\ref{methods: prefetch}).

\subsection{Problem statement}
\label{methods: problem-statement}

Our goal is to find the minimum-time plan that is feasible at a given design point. Feasibility imposes two conditions. First, whenever a tensor dimension is sharded over a mesh axis, that dimension must be divisible by the product of the sizes of the axes that shard it. Second, the per-chip memory footprint of the plan, which we denote by $\mathrm{mem}(\mathrm{plan})$, must not exceed the per-chip memory budget $\mathrm{cap}$. Let $\mathcal{P}$ denote the set of plans whose shardings satisfy the divisibility constraints. With the cost of~\eqnref{eq:prefetch-cost}, we seek
\begin{equation}
V^{\ast}
=
\min_{\substack{\mathrm{plan}\in\mathcal{P}\\
\mathrm{mem}(\mathrm{plan})\le \mathrm{cap}}}
\mathrm{cost}(\mathrm{plan}).
\label{eq:plan-objective}
\end{equation}

Exhaustively enumerating $\mathcal{P}$ is intractable because the number of plans grows as the product of the numbers of shardings available to the layer's tensors. Consider again the query projection $q=xW_q$ on a three-axis mesh. The input $x$ and weight $W_q$ each have three dimensions and therefore each admit $4^3=64$ candidate shardings, while the four-dimensional output $q$, of shape $(B,T,H,Q)$ admits $5^3=125$. Even this single block therefore has $64 \cdot 64 \cdot 125 \approx 5\times10^5$ possible combinations of input, weight, and output shardings. Across an entire layer, the number of possible plans grows combinatorially with its tensors.

Enumeration is unnecessary, however: Equations \ref{eq:plan-cost} and \ref{eq:prefetch-cost} sum block times that each depend only on the block’s own tensor shardings, and SMART-Sharding exploits this locality to build the optimal plan block by block.

\subsection{Cost table}
\label{methods: cost-table}

Before searching for a plan, \system prices each block under every combination of shardings for its tensors and stores the results in a symbolic cost table. For block $b_k$, each row corresponds to a tuple $(s_{\mathrm{in}}, s_W, s_{\mathrm{out}})$ and stores its roofline time $C_k(s_{\mathrm{in}}, s_W, s_{\mathrm{out}})$.

Table~\ref{tab:cost-rows} shows three rows for the query projection $q=xW_q$, with the input fixed to $(B/X,T,D)$. These are the three cases from \S\ref{preliminaries:sharding-plan}: replicating $W_q$ repeats the computation on every chip of $Y$, sharding its $D$ stores less of $W_q$ per chip but adds an all-gather over $Y$, and sharding the heads splits the computation without communication. The complete cost table contains one such row for every combination of shardings that \smart can price. A row depends on which mesh axes shard which dimensions but not on the sizes of those axes. \system therefore builds one symbolic cost table per axis set and reuses it across design points by substituting parameter values (line~1 of Algorithm~\ref{alg:dp} in Appendix~\ref{app:algorithm}).

\subsection{Dynamic program}
\label{methods: dp}

We first solve the problem for the simpler cost of~\eqnref{eq:plan-cost}, without the memory constraint. We substitute the parameter values of a fixed design point into the cost table and assign cost $\infty$ to shardings that violate divisibility.

\begin{figure}[t]
\centering
\includegraphics[width=\columnwidth]{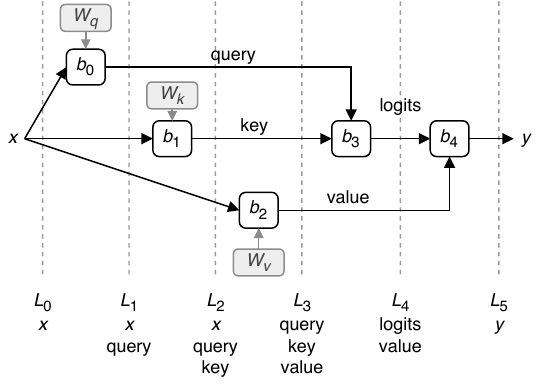}
\caption{Live sets: $L_k$ holds the tensors already produced and still needed by $b_k$ or a later block; only a few are live at once.}
\label{fig:live-sets}
\end{figure}

The dependencies between blocks are captured by the tensors that are \emph{live} at each boundary of the layer. Let boundary $k$ denote the point immediately before block $b_k$, and let $L_k$ contain the tensors that have already been produced but will still be read by $b_k$ or a later block. We additionally include the layer inputs in $L_0$ and the layer outputs in $L_n$ (\figref{fig:live-sets}). A state $\sigma \in \Sigma_k$ assigns a sharding to every tensor in $L_k$.

Executing $b_k$ transitions from a state $\sigma \in \Sigma_k$ to a state $\sigma' \in \Sigma_{k+1}$. The block reads the shardings of its activation inputs from $\sigma$, chooses a sharding $s_{\mathrm{out}}$ for its output, and removes tensors whose last use is $b_k$. Hence $\sigma'$ is determined by $\sigma$ and $s_{\mathrm{out}}$. The block also chooses a sharding $s_W$ for its weight. Since each weight is read by exactly one block, $s_W$ affects no other block and never enters a state, so the transition takes the cheapest one:

\begin{equation}
c_k(\sigma, s_{\mathrm{out}})
=
\min_{s_W}
C_k(\sigma, s_W, s_{\mathrm{out}}).
\label{eq:weight-min}
\end{equation}
A block without a weight, such as the logits block, reads all its inputs from $\sigma$ and has no $s_W$ to choose, so $c_k(\sigma, s_{\mathrm{out}}) = C_k(\sigma, s_{\mathrm{out}})$.
A complete plan is therefore a path through the state spaces $\Sigma_0,\ldots,\Sigma_n$, whose path cost is exactly the plan cost in \eqnref{eq:plan-cost}.

We find the cheapest such path by dynamic programming backward through the layer. Let $V_k(\sigma)$ be the minimum cost of executing blocks $b_k,\ldots,b_{n-1}$ starting from state $\sigma$ at boundary $k$. Since no blocks remain after boundary $n$, $V_n(\sigma)=0$. For $k<n$,
\[
V_k(\sigma)
=
\min_{s_{\mathrm{out}}}
\left[
c_k(\sigma,s_{\mathrm{out}})
+
V_{k+1}(\sigma')
\right],
\]
and the optimal cost is
\[
V^\ast = \min_{\sigma_0 \in \Sigma_0} V_0(\sigma_0).
\]
Recording the minimizing choice in each state lets us recover the corresponding plan by following the recorded choices from $\sigma_0$.

The dynamic program is exact: the remaining blocks' cost depends on earlier choices only through $\sigma$. The running time depends on the number of simultaneously live tensors, not on the size of the layer. With $w = \max_k |L_k|$ and at most $|S|$ shardings per tensor, each boundary has at most $|S|^w$ states, each with at most $|S|$ transitions, one per sharding of the block's output. The $n$ blocks therefore take $O(n|S|^{w+1})$ time. For the transformer layers we study, $w=3$: the query, key, and value tensors.

\subsection{Memory budget}
\label{methods: memory}

We now add the memory constraint of~\eqnref{eq:plan-objective}, still with the cost of~\eqnref{eq:plan-cost}. Like time, memory is additive across the layer. Each row of the cost table also records the bytes $\mathrm{mem}_k(s_{\mathrm{in}},s_W,s_{\mathrm{out}})$ that block $b_k$ keeps resident on each chip: its share of the weight, its optimizer state during training, and the output activations it retains, counted over all layers of the model, which share the plan. With $\mathrm{mem}_{\mathrm{init}}(\sigma_0)$ for the layer inputs,
\[
\mathrm{mem}(\mathrm{plan})
= \mathrm{mem}_{\mathrm{init}}(\sigma_0)
+ \sum_{k=0}^{n-1}\mathrm{mem}_k(s_{\mathrm{in}},s_W,s_{\mathrm{out}}).
\]

The dynamic program of~\S\ref{methods: dp} is no longer sufficient. First, the cheapest weight sharding in~\eqnref{eq:weight-min} may not fit in memory. Second, keeping only the fastest continuation from $\sigma$ may discard a slower one that uses less memory and is the only one that fits.

We therefore replace the single value $V_k(\sigma)$ by a Pareto frontier $F_k(\sigma)$ of memory-time pairs. Each pair $(m,v)\in F_k(\sigma)$ means that blocks $b_k,\ldots,b_{n-1}$ can be executed from $\sigma$ using $m$ additional bytes per chip and time $v$. A pair is \emph{dominated} if another pair uses no more memory and takes no more time; we keep only nondominated pairs. Starting from $F_n(\sigma)=\{(0,0)\}$, each transition of $b_k$ adds its memory $\mu_k=\mathrm{mem}_k(\sigma,s_W,s_{\mathrm{out}})$ and time $C_k=C_k(\sigma,s_W,s_{\mathrm{out}})$ to every pair of the successor frontier:
\begin{equation}
\begin{aligned}
F_k(\sigma)
=\operatorname{Pareto}\Bigl\{
 &(\mu_k+m,\;C_k+v): \\
 &s_W,\ s_{\mathrm{out}},\
 (m,v)\in F_{k+1}(\sigma')
\Bigr\}.
\end{aligned}
\label{eq:frontier}
\end{equation}
Unlike in~\eqnref{eq:weight-min}, each weight sharding is now a separate transition, so a slower but smaller sharding survives whenever it is not dominated. The optimal feasible cost is
\[
V^\ast
=
\min_{\sigma_0\in\Sigma_0}
\ \min_{\substack{
(m,v)\in F_0(\sigma_0)\\
m+\mathrm{mem}_{\mathrm{init}}(\sigma_0)\le\mathrm{cap}
}}
v,
\]
and each pair records the transition and successor pair it came from, so the plan is recovered as before.

Pareto pruning is exact: earlier choices add the same memory and time to every pair in $F_k(\sigma)$, so a dominated pair stays dominated in every complete plan, and the pair that dominates it fits whenever it does. A pair that cannot fit is dropped at once: with $\underline{m}_k$ the least memory blocks $b_0,\ldots,b_{k-1}$ can add, $F_k(\sigma)$ keeps only pairs with $m \le \mathrm{cap}-\mathrm{mem}_{\mathrm{init}}(\sigma_0)-\underline{m}_k$.

\subsection{Weight prefetching}
\label{methods: prefetch}

Finally, we use the cost of~\eqnref{eq:prefetch-cost}, for which each row of the cost table stores $\hat C_k$ and $G_k$ instead of $C_k$. In Table~\ref{tab:cost-rows}, for example, the row $(D/Y,H,Q)$ has $\hat C_k=\max(\text{compute},\text{HBM})$ and $G_k=DHQ/\beta_Y$. The cost of~\eqnref{eq:prefetch-cost}, however, is no longer additive in a single time value: whether the remaining blocks should trade block time for gather time depends on the blocks before them.

We therefore extend the Pareto frontier of~\S\ref{methods: memory} from pairs $(m,v)$ to triples $(m,v,g)$, where $v$ is the block time and $g$ the gather time of the remaining blocks. A triple is dominated if another triple is no larger in memory, block time, and gather time. Starting from $F_n(\sigma)=\{(0,0,0)\}$, each transition adds $(\mu_k,\hat C_k,G_k)$ to every triple of the successor frontier in~\eqnref{eq:frontier}, and the optimal feasible cost is
\[
V^\ast
=
\min_{\sigma_0\in\Sigma_0}
\ \min_{\substack{
(m,v,g)\in F_0(\sigma_0)\\
m+\mathrm{mem}_{\mathrm{init}}(\sigma_0)\le\mathrm{cap}
}}
\max(v,g).
\]
Pareto pruning remains exact, since $\max(v,g)$ is nondecreasing in both $v$ and $g$. The frontier may grow larger, because a triple can now survive by trading block time against gather time as well as memory; for gpt-oss-synthetic-3 on the three-axis mesh shapes of \S\ref{sec:evaluation}, a nonempty frontier holds \N{frontierTriples} triples on average.

Since every layer of the model uses the same plan, the output of one layer is the input of the next; we therefore require the layer output to keep the sharding of the layer input and run the dynamic program once per input sharding $\sigma_0$. Algorithm~\ref{alg:dp} in Appendix~\ref{app:algorithm} gives the full procedure with the memory budget and weight prefetching.

\section{Evaluation}
\label{sec:evaluation}

We first measure the cost of building the symbolic cost table and of each search that reuses it (\S\ref{eval:search-cost}). We then apply \system to its two use cases (\S\ref{eval:speedup}): finding the best plan and mesh shape for each of five models, and exploring how the number of experts and the expert width affect training efficiency. Finally, two case studies show which sharding decisions produce these speedups (\S\ref{eval:case-studies}).

\subsection{Experimental setup}
\label{eval:setup}

\textbf{Models and workloads.}
Table~\ref{tab:family} lists our five synthetic MoE models, which follow the GPT-OSS layer of \figref{fig:layer}~\cite{agarwal2025gptoss} and scale $D$, $H$, $E$, and $L$ together. Each model uses $H/4$ key-value heads, head dimension $Q=256$, and expert width $F=D/4$, and every layer uses full attention. Each token is routed to $\phi=1.5$ expert slots on average; tokens are split into $G=32{,}768$ groups. Active parameter counts exclude the embedding and the router; total counts include both, with vocabulary size $V=256{,}128$. All workloads use $B=2048$ and $T=16{,}384$. Since transformer layers repeat, our search optimizes one layer and reuses its sharding plan across the layers.

For the second use case (\S\ref{eval:moe-configuration}), we run two sweeps on gpt-oss-synthetic-3, varying the number of experts $E\in\{16,64,128,256,512\}$ and the expert width $F\in\{D/4,D/2,D,2D,4D\}$. In both sweeps, we keep the active parameter count constant at 0.767T. Varying $E$ leaves it unchanged, since each token still uses the same number of experts. Varying $F$ changes each layer's active parameters, so we use $L\in\{240,198,147,96,57\}$ layers for these widths, respectively, which keeps the count within 1\% of 0.767T. All other parameters are fixed.

\begin{table}[t]
\centering
\caption{Our synthetic MoE model family. $H$ is the
number of query heads; each model has $H/4$
key-value heads and expert width $F=D/4$. Total and active
parameters in trillions; active counts $\phi=1.5$ expert slots per token.}
\label{tab:family}
\scriptsize
\setlength{\tabcolsep}{3pt}
\begin{tabular}{@{}lrrrrrr@{}}
\toprule
Model & $D$ & $H$ & $E$ & $L$ & Total & Active \\
\midrule
gpt-oss-synthetic-1 & 15360 & 64  & 16  & 160 & 0.558T & 0.143T \\
gpt-oss-synthetic-2 & 20480 & 128 & 64  & 200 & 4.37T  & 0.430T \\
gpt-oss-synthetic-3 & 24576 & 160 & 128 & 240 & 14.5T  & 0.767T \\
gpt-oss-synthetic-4 & 28672 & 192 & 256 & 280 & 45.2T  & 1.25T \\
gpt-oss-synthetic-5 & 30720 & 256 & 512 & 320 & 118T   & 1.95T \\
\bottomrule
\end{tabular}
\end{table}

\textbf{System and mesh shapes.}
We model one pod of $N=32{,}768$ TPU v7 (Ironwood) chips using their compute, HBM, and interconnect parameters. The pod is synthetic: Ironwood pods today have at most 9,216 chips~\cite{vahdat2025ironwood,google2026tpu}. Each chip processes $BT/N=1024$ tokens. For each workload, we consider all 27 mesh shapes with one to three axes, treating permutations of axis sizes as equivalent under our homogeneous interconnect model. We write a mesh shape as $X\times Y\times Z$ with $X\ge Y\ge Z$, omitting axes of size one, so $X$ is always the largest axis.

\textbf{Cost and feasibility.}
We estimate per-layer time using \smart's roofline model with weight prefetching (\eqnref{eq:prefetch-cost}). A plan is feasible if it satisfies the two conditions of~\S\ref{methods: problem-statement}, with the memory budget $\mathrm{cap}$ set to 110\% of one chip's 192~GB HBM capacity. This 10\% tolerance is a tunable threshold chosen empirically and applied equally to all methods. The footprint is that of~\S\ref{methods: memory}, except that the attention scores and their product with the values are rematerialized rather than retained. As in~\S\ref{methods: prefetch}, the layer output keeps the sharding of the layer input.

\textbf{Comparison and metrics.}
At each design point, we evaluate all $4^{|A|}$ \strategy plans of~\S\ref{preliminaries:strategy-based} under the same cost model and feasibility conditions as \system. We report the speedup, the ratio of the best feasible \strategy plan's predicted per-layer time to \system's. Unless a comparison fixes the mesh shape, each method selects its fastest feasible mesh shape from the same 27. In the case studies (\S\ref{eval:case-studies}), times are normalized so that the \strategy plan of that comparison takes 100 units of time; these units are not comparable across case studies.

\subsection{Search scalability and amortization}
\label{eval:search-cost}

\textbf{Search space.}
On three mesh axes, one layer admits \N{plansThree} candidate plans, of which only $4^3=64$ are \strategy plans (Table~\ref{tab:search-cost}). The cost table is much smaller because it covers each block separately. A plan fixes the sharding of every tensor in the layer, so the number of plans multiplies across tensors. The table instead lists, for each block, the tuples $(s_{\mathrm{in}}, s_W, s_{\mathrm{out}})$ of its own shardings, so its size adds across blocks: \N{tuplesThree} tuples, of which \N{rowsThree} are valid and become rows. The table is built once, in \N{buildThree}~s, and divisibility and the memory budget are applied during the search.

\textbf{Amortized search cost.}
For each design point, \system substitutes its parameter values into the table of its axis set and runs the dynamic program. On the 19 three-axis mesh shapes of gpt-oss-synthetic-3, this takes a median of \N{solveThree}~s per design point. Our sweeps search 351 design points (13 model variants on 27 mesh shapes) with only three tables, one per number of axes. Even amortized over only the \N{scalePointsThree} three-axis design points of the model-scale sweep (\S\ref{eval:speedup}), the three-axis build adds \N{buildPerPoint}~s per design point, \N{buildPerPointPct}\% of the median search time. All timings are CPU wall times\footnote{Measured on 128 AMD EPYC CPU cores using 64 processes.}.

\begin{table}[t]
\centering
\caption{Plans of one layer and cost-table size by
number of mesh axes. Each table is built once per
axis set.}
\label{tab:search-cost}
\scriptsize
\setlength{\tabcolsep}{3pt}
\begin{tabular}{@{}lrrr@{}}
\toprule
 & 1 axis & 2 axes & 3 axes \\
\midrule
Candidate plans
    & \N{plansOne} & \N{plansTwo} & \N{plansThree} \\
\Strategy plans
    & 4 & 16 & 64 \\
\midrule
Block sharding tuples
    & \N{tuplesOne} & \N{tuplesTwo} & \N{tuplesThree} \\
Cost-table rows
    & \N{rowsOne} & \N{rowsTwo} & \N{rowsThree} \\
Table build (s), once
    & \N{buildOne} & \N{buildTwo} & \N{buildThree} \\
\bottomrule
\end{tabular}
\end{table}

\subsection{Optimal plans versus \strategy plans}
\label{eval:speedup}

Having established that large-scale sharding search is practical, we now examine what this larger search space reveals. We compare \system with the \strategy plans across model scales and MoE configurations, considering both the speedup and the ability to find feasible plans across mesh shapes.

\begin{figure}[!tb]
  \centering

  \includegraphics[width=0.85\columnwidth]
    {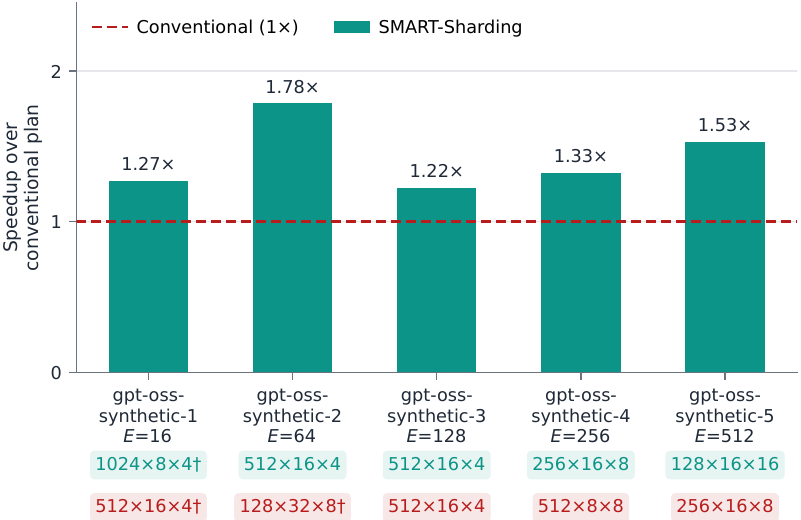}
  \par\smallskip\textbf{(a)}

  \vspace{2pt}

  \includegraphics[width=0.85\columnwidth]
    {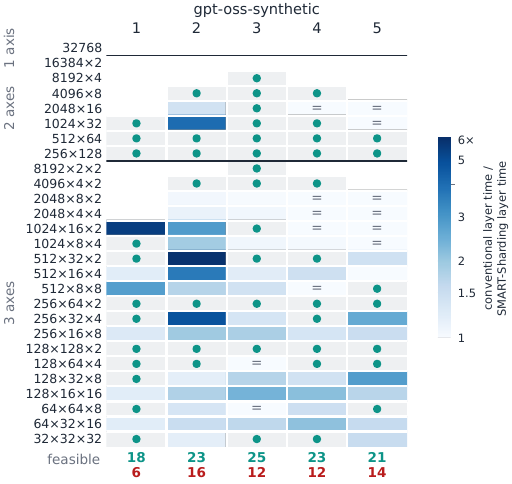}
  \par\smallskip\textbf{(b)}

  \caption{\system versus \strategy plans across five MoE models.
  (a) Speedup of \system's fastest feasible plan over the best \strategy plan, which is normalized to $1\times$ for each model (dashed line), annotated with the selected mesh shapes ($\dagger$: representative of tied shapes). (b) Speedup on each mesh shape ($=$: tie; dot: only \system is feasible; blank: neither is feasible). Bottom counts show feasible mesh shapes out of 27.}
  \label{fig:model-scale}
\end{figure}

\begin{figure*}[!tb]
  \centering
  \begin{minipage}{0.39\textwidth}
    \centering
    \includegraphics[width=\linewidth]{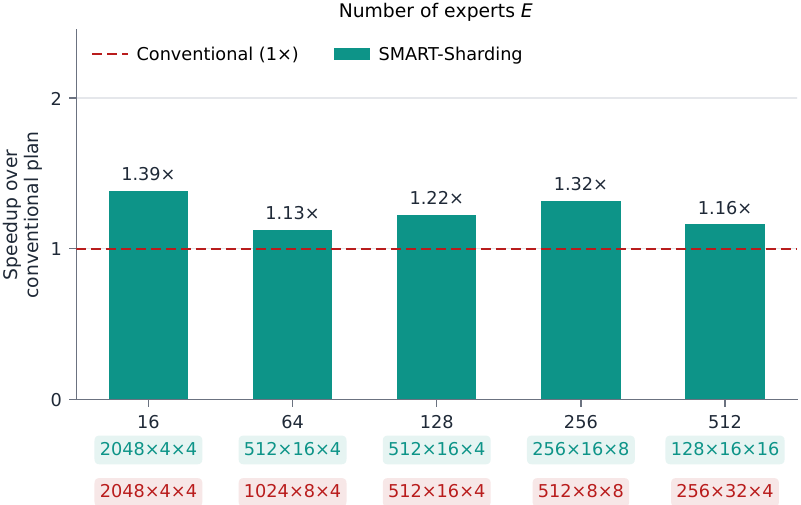}
    \par\smallskip\textbf{(a)}
  \end{minipage}
  \hspace{0.02\textwidth}
  \begin{minipage}{0.39\textwidth}
    \centering
    \includegraphics[width=\linewidth]{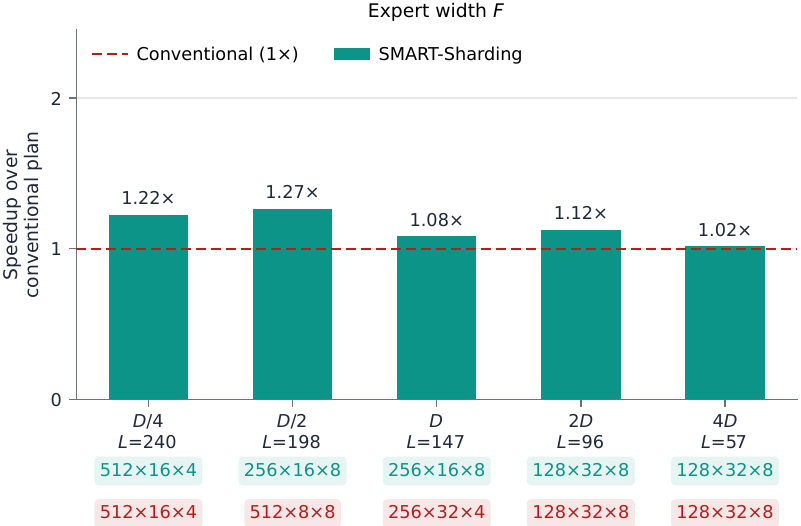}
    \par\smallskip\textbf{(b)}
  \end{minipage}

  \caption{\system versus \strategy plans as we vary (a) the number of experts $E$ and (b) the expert width $F$ of gpt-oss-synthetic-3. Speedup of \system's fastest feasible plan over the best \strategy plan, which is normalized to $1\times$ at each point (dashed line), annotated with the selected mesh shapes; (b) also lists the layer count $L$ at each width (\S\ref{eval:setup}).}
  \label{fig:lines}
\end{figure*}

\subsubsection{Model scale}
\label{eval:model-scale}
For the first use case, Figure~\ref{fig:model-scale}(a) compares \system with the best feasible \strategy plan for each of the five models, allowing each method to select its fastest feasible mesh shape. \system's plans are \N{scaleSpeedupMin}--\N{scaleSpeedupMax}$\times$ faster, with a median speedup of \N{scaleSpeedupMedian}$\times$. Forward MFU, the layer's forward FLOPs divided by its predicted time and the aggregate peak compute of the $N$ chips, improves by the same factors, since both plans run the same forward computation on the same chips. Since every \strategy plan is also a candidate plan for \system, the speedup cannot be below one.

\textbf{Feasibility across mesh shapes.}
Figure~\ref{fig:model-scale}(b) compares the methods on each of the 27 mesh shapes, revealing an additional benefit of the larger search space. Across the five models, no \strategy plan is feasible at \N{scaleStratInfeasible} design points, yet \system finds feasible plans at \N{scaleOursOnly} of them. The \strategy plans are constrained by their roles: at \N{scaleStratFailDivisibility} design points, every role assignment splits some dimension across more chips than its size, such as the batch $B=2048$ across a 4,096-chip axis, and at \N{scaleStratFailMemory}, none fits the memory budget. For example, TP fixes which weight dimensions an axis shards, and replicating weights to avoid incompatible dimensions can exceed HBM capacity. In contrast, \system can choose the sharded dimension and degree of replication independently for each tensor. Its remaining infeasible design points have a mesh axis that divides none of the weight dimensions, forcing excessive replication.

\textbf{Speedup on the same mesh shape.}
Figure~\ref{fig:model-scale}(b) also compares the two methods on each mesh shape separately, which isolates the effect of the sharding plan from the choice of mesh shape. Among the \N{scaleBothFeasible} design points where both methods are feasible, \system is strictly faster at \N{scaleOursFaster} and ties at \N{scaleTies}. The speedup reaches \N{scaleMeshSpeedupMax}$\times$, with a median of \N{scaleMeshSpeedupMedian}$\times$. The largest speedups occur on mesh shapes with a 16- or 32-chip axis, where the best feasible \strategy plans assign TP to that axis and communicate activations around the projections. Figure~\ref{fig:case-one} in \S\ref{eval:case-studies} shows one such design point block by block.

The speedup between the fastest feasible plans in Figure~\ref{fig:model-scale}(a) need not match the speedup on a fixed mesh shape, since each method can select a different mesh shape. For gpt-oss-synthetic-3, both select $512\times16\times4$, so the \N{scaleSpeedupS3}$\times$ speedup comes entirely from the sharding plan. For gpt-oss-synthetic-2, \system also selects $512\times16\times4$, but the feasible \strategy plans on that mesh shape are \N{scaleStratSlowdownS2}$\times$ slower: they must assign TP to the 16-chip axis, while faster role assignments replicate weights along the 512-chip axis and exceed the memory budget. The best \strategy plans instead use one of three tied mesh shapes ($128\times32\times8$ in the figure), yielding a smaller overall speedup of \N{scaleSpeedupS2}$\times$. Therefore, the speedup does not grow monotonically with model size, but depends on both sharding flexibility and the feasible mesh shapes.

\subsubsection{Sensitivity to MoE configuration}
\label{eval:moe-configuration}

We next examine how the speedup and the feasible mesh shapes change with the MoE configuration, varying the number of experts and their width independently from gpt-oss-synthetic-3.

\textbf{Number of experts.}
Figure~\ref{fig:lines}(a) varies $E$ from 16 to 512 with $F$, $L$ and the other dimensions of gpt-oss-synthetic-3 fixed. \system's plan is faster at every $E$, by \N{expertsSpeedupMin}--\N{expertsSpeedupMax}$\times$, and it finds a feasible plan on \N{expertsFeasibleOurs} of the 27 mesh shapes at every $E$, compared with \N{expertsFeasibleStratMin}--\N{expertsFeasibleStratMax} for the \strategy plans. Both methods move to mesh shapes with a shorter largest axis as $E$ grows, from $2048\times4\times4$ at $E=16$ to $128\times16\times16$ and $256\times32\times4$ at $E=512$, spreading the expert weights over more chips. \system's plan goes further and shards the experts over both short axes, over up to \N{expertsChipsOursMax} chips rather than \N{expertsChipsStratMax}. The \strategy plans cannot: SP+EP on both short axes leaves the largest axis to RDP, since FSDP would split $D$ over all 32,768 chips, and replicating every weight across that axis exceeds the memory budget. Figure~\ref{fig:case-two} in \S\ref{eval:case-studies} shows the same choice block by block for gpt-oss-synthetic-4, where sharding the experts over both short axes halves the expert-weight gathers.

\textbf{Expert width.}
Figure~\ref{fig:lines}(b) varies $F$ from $D/4$ to $4D$ at fixed active parameters, so the layer count falls from 240 to 57 (\S\ref{eval:setup}). \system's plan is faster at every width, by \N{widthSpeedupMin}--\N{widthSpeedupMax}$\times$, and it finds a feasible plan on \N{widthFeasibleOurs} of the 27 mesh shapes at every $F$, compared with \N{widthFeasibleStratMin}--\N{widthFeasibleStratMax} for the \strategy plans. The speedup, however, does not grow with $F$: it is \N{widthSpeedupDiv4}$\times$ at $F=D/4$ and \N{widthSpeedupFourD}$\times$ at $F=4D$. At $F=2D$ and $4D$ both methods select $128\times32\times8$ and shard the MoE block alike, so the \N{widthSpeedupTwoD}$\times$ speedup at $F=2D$ comes from attention alone, as in Figure~\ref{fig:case-one}, and at $F=4D$ both plans are weight-gather bound and gather the expert weights alike, leaving \N{widthSpeedupFourD}$\times$.

Across the two sweeps, \system's plan is strictly faster at \N{sweepsOursFaster} of the \N{sweepsBothFeasible} design points where both methods are feasible, and it is feasible at another \N{sweepsOursOnly} design points where no \strategy plan is. The speedup and the added feasible mesh shapes thus persist across MoE configurations.

\subsection{Case studies}
\label{eval:case-studies}

Two design points show where the gains come from. In the first, both \strategy and \system hold the mesh shape fixed, isolating the effect of the sharding plan; in the second, each method chooses its best mesh shape. Appendix~\ref{app:case-studies} gives each plan's per-block costs and full shardings, where AG, RS, and A2A denote all-gather, reduce-scatter, and all-to-all.

\begin{figure}[t]
  \centering
  \includegraphics[width=\columnwidth]{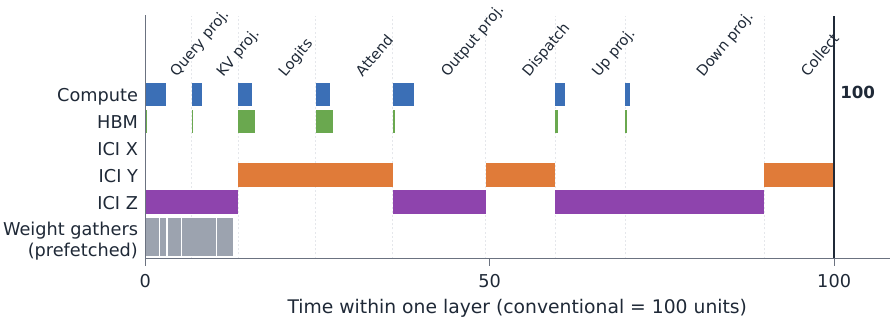}
  \par\smallskip\textbf{(a)} Conventional
  \par\medskip
  \includegraphics[width=\columnwidth]{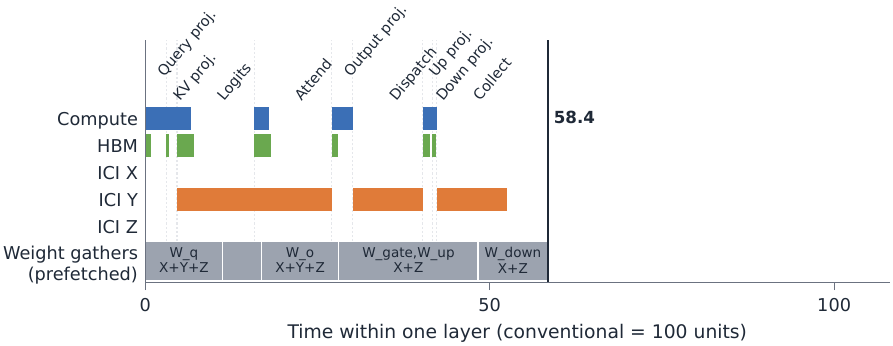}
  \par\smallskip\textbf{(b)} \system
  \caption{Roofline cost timelines for gpt-oss-synthetic-3 on $128\times32\times8$: (a) the best \strategy plan and (b) \system. Blocks are placed end to end, each as wide as its roofline time; the vertical line marks the layer time, the larger of the block and weight-gather totals (\S\ref{methods: prefetch}). Times are normalized so that the layer time of the \strategy plan in (a) is 100. The plots show cumulative costs, not execution schedules.}
  \label{fig:case-one}
\end{figure}

\textbf{Separating activation and weight sharding.}
Figure~\ref{fig:case-one} compares the two methods for gpt-oss-synthetic-3 on $128\times32\times8$. The best \strategy plan assigns FSDP to $X$, SP+EP to $Y$, and TP to $Z$. With TP on $Z$, each of the five projections all-gathers its input or reduce-scatters its output over $Z$. These collectives are the $Z$ bars in Figure~\ref{fig:case-one}(a), and they take most of the layer time, which we set to 100 units of time. \system's plan differs in two ways (see the full sharding plans in Appendix \ref{app:case-studies}): $Z$ shards the batch, so no projection moves activations, and every weight is sharded over all three axes and gathered before use. For example, $W_q$ is stored as $(D/(X\cdot Y),\,H/Z,\,Q)$ and gathered to $(D,\,H,\,Q)$, while the expert weights stay sharded by expert over $Y$. With no activation collectives, the projections become compute-bound, and the block sum falls from 100 to \N{caseOneBlocks} units. The other four blocks are the same in both plans. The weight gathers grow from \N{caseOneStratGathers} to \N{caseOneGathers} units and now set the layer time, which falls from 100 to \N{caseOneOurs} units, a \N{caseOneSpeedup}$\times$ speedup.

No \strategy plan can shard the weights over $Z$ the same way. Sharding a weight over $Z$ requires a role on $Z$ that shards weights, and none of the three fits. TP shards the heads but also moves the activations, as shown above. FSDP and SP+EP shard $D$, but $X$ and $Y$ already shard $D$, and $D=24{,}576$ cannot be split evenly over all 32,768 chips. The remaining role, RDP, replicates the weights over $Z$, so its gathers use only the $X$ and $Y$ links and take \N{caseOneZdp} units, longer than the TP plan's whole layer.

\begin{figure}[t]
  \centering
  \includegraphics[width=\columnwidth]{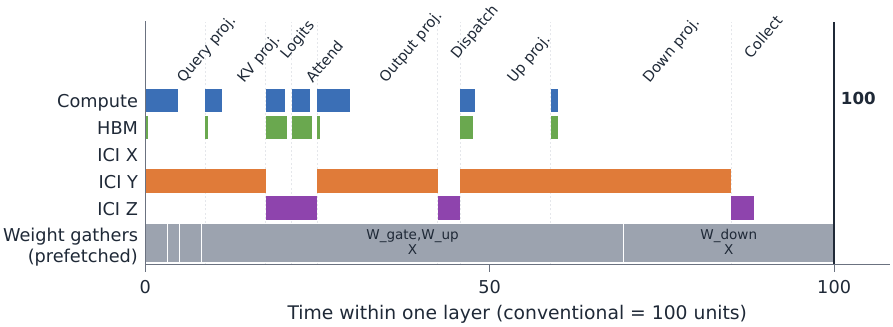}
  \par\smallskip\textbf{(a)} Conventional
  \par\medskip
  \includegraphics[width=\columnwidth]{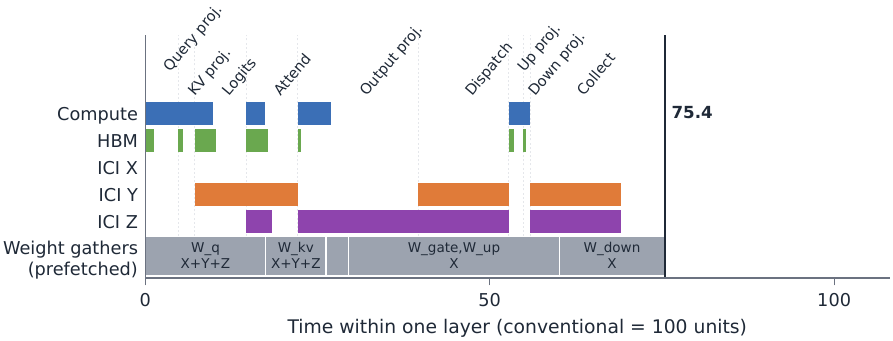}
  \par\smallskip\textbf{(b)} \system
  \caption{Roofline cost timelines for each method's best design for gpt-oss-synthetic-4: (a) the best \strategy plan on $512\times8\times8$ and (b) \system's plan on $256\times16\times8$. Lanes follow Figure~\ref{fig:case-one}; times are normalized so that the layer time of the \strategy plan in (a) is 100.}
  \label{fig:case-two}
\end{figure}

\textbf{Experts sharded over two axes.}
Figure~\ref{fig:case-two} compares each method's best design for gpt-oss-synthetic-4, which has $E=256$ experts. Both plans are bound by weight gathers, and most of the gather time goes to the expert weights. The best \strategy plan runs on $512\times8\times8$ with FSDP on $X$, TP on $Y$, and SP+EP on $Z$. It shards the experts 8 ways over $Z$ and their width 8 ways over $Y$, so each chip gathers $1/64$ of the expert weights, which takes \N{caseTwoStratMoE} of its 100 units of layer time. \system's plan runs on $256\times16\times8$ and shards the experts 128 ways over $Y$ and $Z$ together. Each chip then gathers two whole experts, or $1/128$ of the expert weights, and the expert gathers drop by half to \N{caseTwoOursMoE} units. The trade-off is in attention, where $Y$ shards the sequence and $Z$ shards the batch. The query and key-value weights are therefore gathered whole over all three axes, as in case~1. That is the only extra cost that shows up in the layer time, which falls from 100 to \N{caseTwoOurs} units, a \N{caseTwoSpeedup}$\times$ speedup.

On this mesh shape, no \strategy plan can shard the experts over both $Y$ and $Z$. SP+EP is the only option that shards experts, and it also shards $D$ of the attention weights. With SP+EP on $Y$ and $Z$, FSDP or SP+EP on $X$ splits $D=28{,}672$ over all 32,768 chips, and TP on $X$ splits the $H=192$ query heads over the 256 chips of $X$. In both cases the dimension is smaller than the number of chips, which the divisibility condition of \S\ref{methods: problem-statement} forbids. With RDP on $X$, every weight is replicated over those 256 chips, and the plan exceeds the memory budget. Only \N{caseTwoFits} of the 64 \strategy plans are feasible on this mesh shape, and the best takes \N{caseTwoStratHere} units. The \strategy search therefore selects $512\times8\times8$, where $Y\cdot Z=64$, so each chip gathers at least $1/64$ of the expert weights. On that shape, \system's plan is the same as the \strategy plan.
\section{Limitations}
\system makes per-tensor sharding search practical across a wide range of model and system configurations. Its current model has the following limitations:
\begin{itemize}[nosep]
    \item The model focuses on the forward pass, while accounting for gradient and optimizer-state memory in the per-chip footprint. It does not yet include backward-pass computation or the communication overhead of gradient reduction. Incorporating these costs is an extension to the model and does not change the paper's focus on making per-tensor sharding search practical.

    \item \system does not model optimizations such as pipeline parallelism or weight offloading to host memory. These extensions are complementary to our core symbolic modeling and dynamic programming approach and are left for future work.
\end{itemize}
\section{Conclusion}

We present \system, a new algorithm for scalable per-tensor sharding search in LLM training built on top of \smart using symbolic roofline modeling and dynamic programming. \system constructs reusable symbolic cost tables and uses a memory-aware dynamic program to find the minimum-time feasible sharding plan under the analytical model without enumerating complete plans. By reusing these tables across model and system configurations, \system enables joint optimization of tensor shardings and network topology, as well as efficient exploration of different model parameters. Designing efficient sharding plans has traditionally relied on a small set of hand-crafted parallelism strategies. We believe \system opens the door to systematically exploring a much larger design space and discovering more efficient ways to train LLMs.

\bibliography{references}
\bibliographystyle{mlsys2025}

\newpage
\appendix
\clearpage

\section{\system's algorithm}
\label{app:algorithm}

Algorithm~\ref{alg:dp} combines the dynamic program of \S\ref{methods: dp} with the memory budget and weight prefetching. It runs the dynamic program once per input sharding $\sigma_0$ of the layer.

\begin{algorithm}[h]
\caption{\system at one design point.}
\label{alg:dp}
\begin{algorithmic}[1]

\REQUIRE Cost table; design point; memory budget $\mathrm{cap}$;
         live sets $L_0,\dots,L_n$
\ENSURE $V^{\ast}$ and a plan that attains it

\STATE evaluate the cost table at the design point, with cost $\infty$
for shardings that violate divisibility

\FOR{each $\sigma_0 \in \Sigma_0$}
    \STATE $F_n(\sigma) \gets \{(0,0,0)\}$ if $\sigma$ gives the layer
    outputs the shardings of the inputs in $\sigma_0$, else $\emptyset$
    \FOR{$k=n-1$ \textbf{ down to } $0$}
        \FOR{each $\sigma \in \Sigma_k$}
            \STATE $F_k(\sigma) \gets \operatorname{Pareto}\bigl\{
            (\mu_k+m,\ \hat C_k+v,\ G_k+g):$
            $s_W,\ s_{\mathrm{out}},\ (m,v,g)\in F_{k+1}(\sigma')\bigr\}$
            \STATE record the transition and successor triple of each
            kept triple
        \ENDFOR
    \ENDFOR
    \STATE $V(\sigma_0) \gets \min\{\max(v,g) : (m,v,g)\in F_0(\sigma_0),$
    $m+\mathrm{mem}_{\mathrm{init}}(\sigma_0)\le\mathrm{cap}\}$
\ENDFOR

\STATE $V^\ast \gets \min_{\sigma_0 \in \Sigma_0} V(\sigma_0)$

\STATE follow the recorded transitions from the triple that attains
$V^\ast$ to recover the plan

\STATE \textbf{return} $V^\ast$, plan

\end{algorithmic}
\end{algorithm}

\section{Related Work}
\label{sec:related}

\paragraph{Parallelism strategies.}
Training systems compose a small set of named strategies: data parallelism and FSDP, tensor parallelism, sequence parallelism, and expert parallelism. In practice, their degrees and mesh-axis assignments are often chosen by rules of thumb, such as keeping tensor parallelism within a node on GPU clusters \citep{narayanan2021megatron} or roofline arithmetic over mesh axes on TPUs \citep{scaling-book}, or by sweeping configurations under an analytical model, as Calculon does across hardware, workload, and parallelism configurations
\citep{isaev2023calculon}.
The \strategy strategy in this paper (\S\ref{preliminaries:strategy-based})
assigns one role per mesh axis for the whole layer. \system builds on \smart's symbolic roofline model \citep{kushnir2026design} but prices every candidate combination of tensor shardings within each block, allowing different blocks to use the same mesh axis for different forms of parallelism. Its search includes the \strategy strategies as special cases.

\paragraph{Automatic parallelization.} Several systems automatically search for efficient parallelization plans for distributed training. OptCNN and PaSE use dynamic programming to optimize how computation graphs are partitioned across devices \citep{jia2018optcnn,elango2021pase}. TensorOpt additionally considers memory and execution time tradeoffs during this search \citep{cai2022tensoropt}. FlexFlow searches operator parallelism and device placement using simulation and MCMC \citep{jia2019flexflow}. Alpa combines an ILP for intra-operator parallelism with dynamic programming for pipeline parallelism, using analytical communication costs and profiling \citep{zheng2022alpa}. Galvatron searches combinations of established parallelism strategies using dynamic programming \citep{miao2022galvatron}, while UniAP jointly optimizes inter- and intra-layer parallelism through mixed-integer quadratic programming \citep{lin2025uniap}. These systems address different aspects of distributed execution, including operator placement, parallelism strategies, and pipeline partitioning. \system focuses on a complementary problem: making comprehensive per-tensor sharding search practical across TPU mesh shapes and workloads. Rather than repeatedly constructing costs for each configuration, it builds a reusable symbolic table of local sharding costs and uses memory-aware dynamic programming to find the minimum-cost plan under the analytical model without enumerating complete plans.

\section{Case studies: per-block costs and shardings}
\label{app:case-studies}

\begin{figure*}[t]
  \centering
  \includegraphics[width=0.8\textwidth]{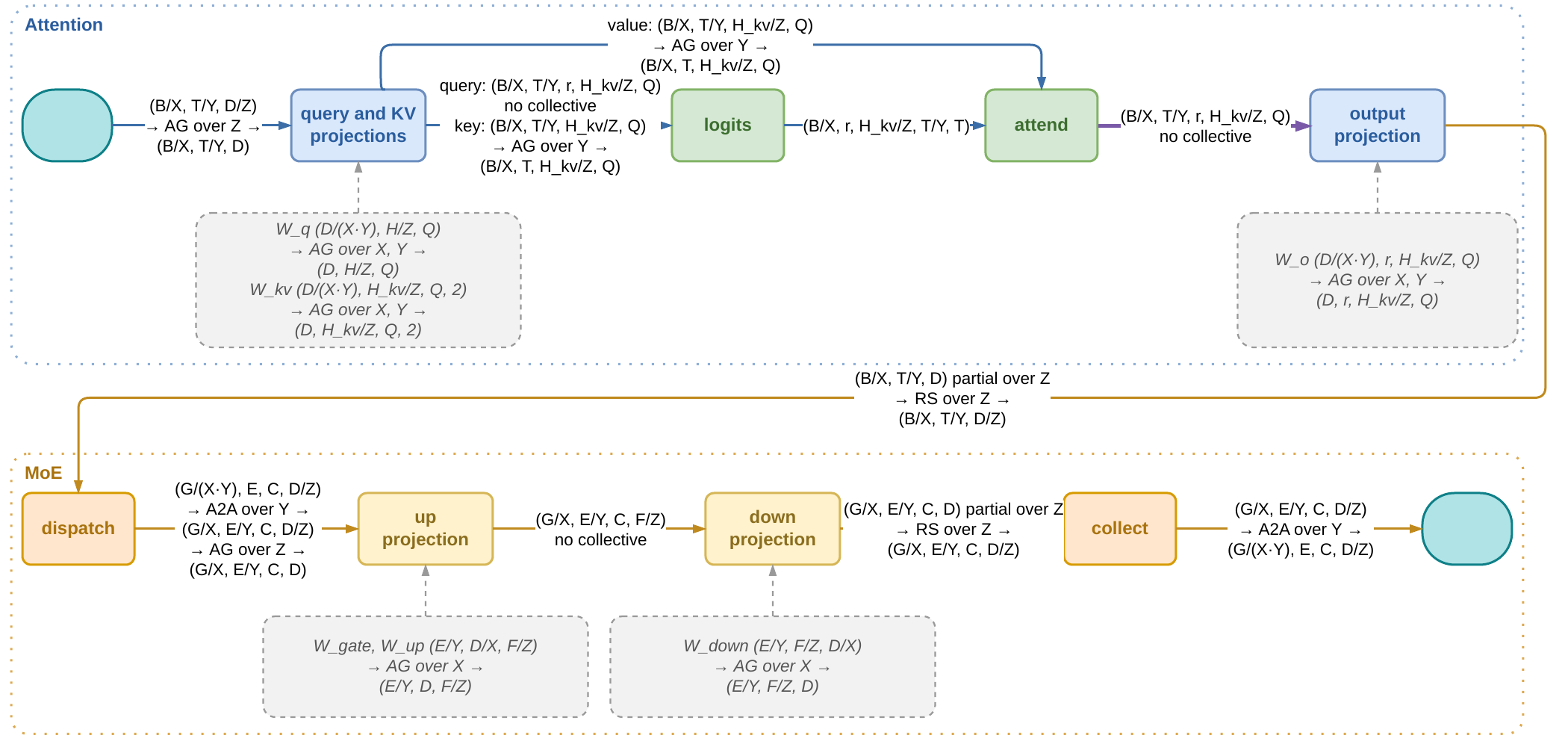}
  \par\smallskip\textbf{(a)} Conventional
  \par\medskip
  \includegraphics[width=0.8\textwidth]{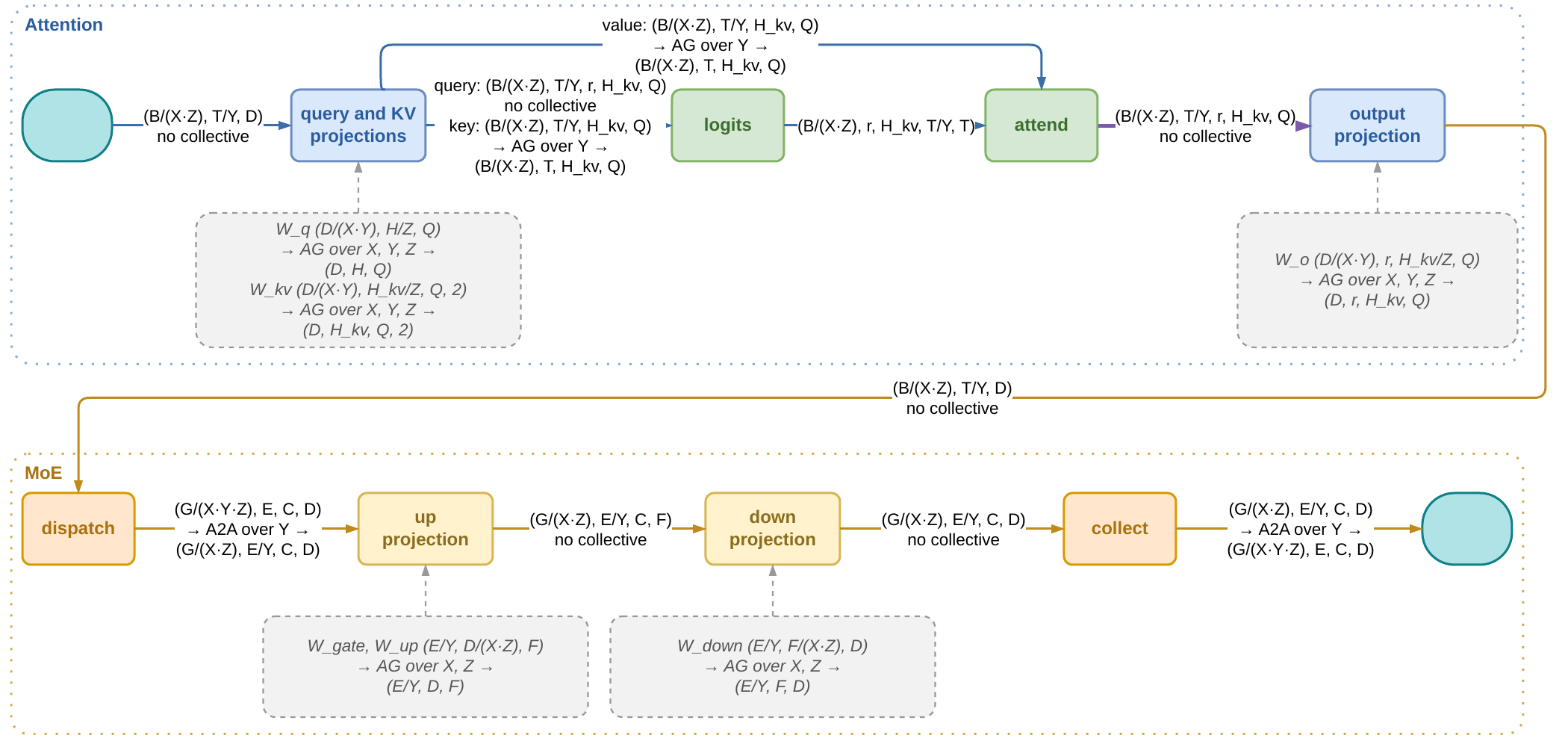}
  \par\smallskip\textbf{(b)} \system
  \caption{Sharding plans for gpt-oss-synthetic-3 on
  $128\times32\times8$:
  (a) the best \strategy plan ($X$: FSDP; $Y$: SP+EP; $Z$: TP) and (b) \system. Tensor dimensions denote batch ($B$), sequence ($T$), model dimension ($D$), query and key-value heads ($H$, $H_{kv}$, with $r=H/H_{kv}$), head dimension ($Q$), experts ($E$), token groups ($G$), expert capacity ($C$), and expert width ($F$).}
  \label{fig:case-one-shardings}
\end{figure*}

\begin{figure*}[t]
  \centering
  \includegraphics[width=0.8\textwidth]{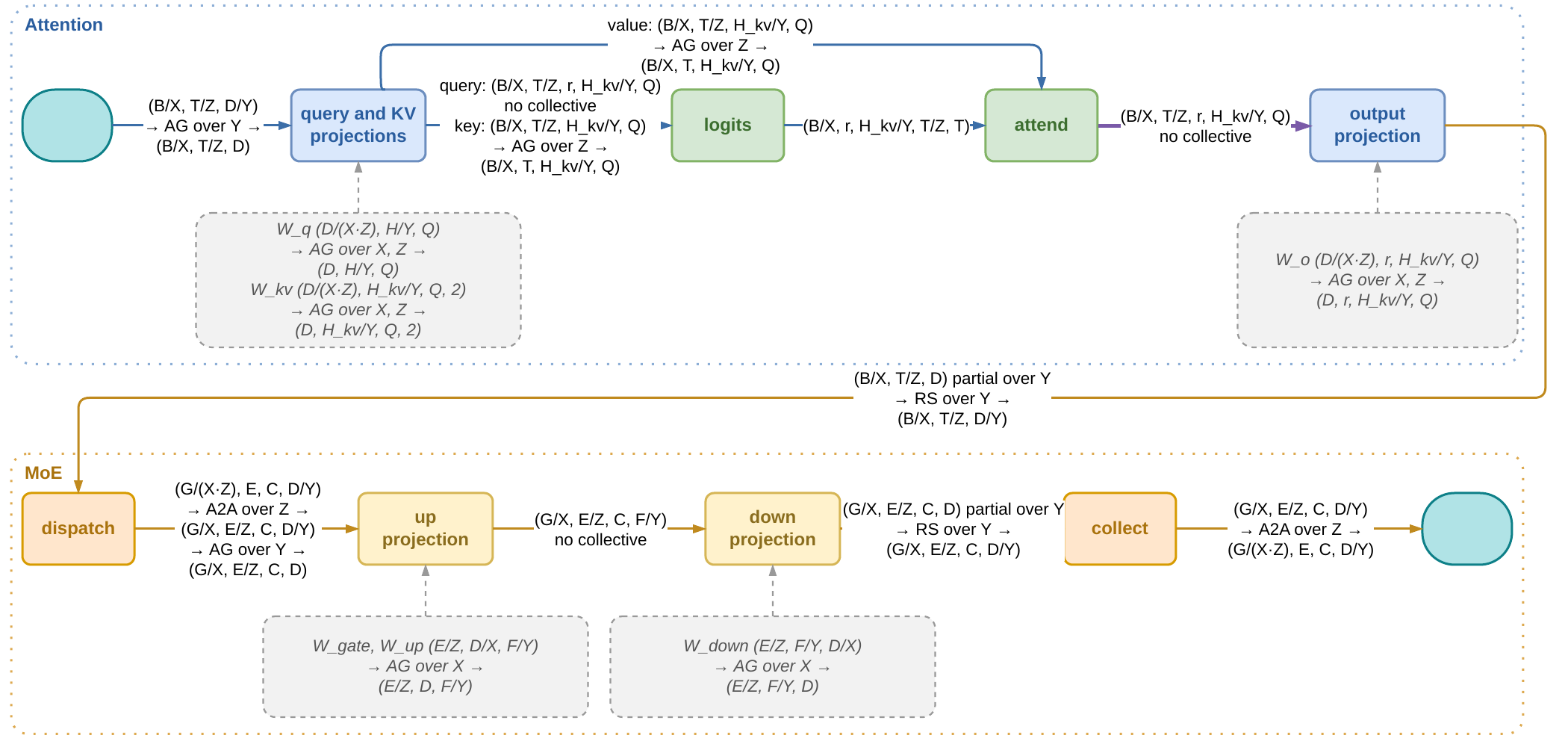}
  \par\smallskip\textbf{(a)} Conventional
  \par\medskip
  \includegraphics[width=0.8\textwidth]{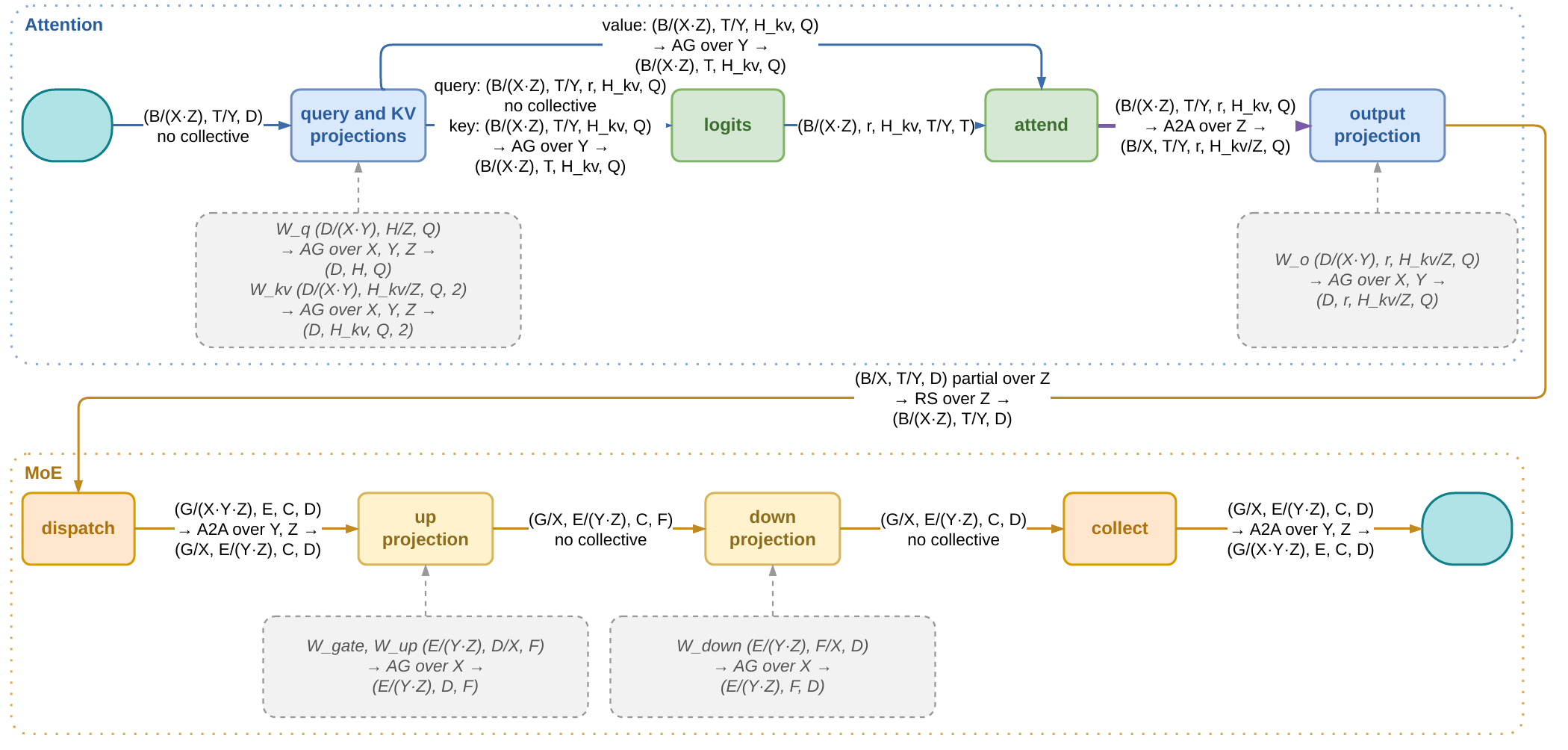}
  \par\smallskip\textbf{(b)} \system
  \caption{Sharding plans for each method's best design for gpt-oss-synthetic-4: (a) the best \strategy plan ($X$: FSDP; $Y$: TP; $Z$: SP+EP) on $512\times8\times8$ and (b) \system on $256\times16\times8$. Symbols follow Figure~\ref{fig:case-one-shardings}.}
  \label{fig:case-two-shardings}
\end{figure*}

This appendix provides the per-block costs and complete sharding plans for the case studies in \S\ref{eval:case-studies}. Tables~\ref{tab:case-one} and~\ref{tab:case-two} report compute, HBM access, activation communication, and prefetched weight-gather costs. Each block's time is its largest roofline term, shown in bold; the predicted layer time is the larger of the block-time sum and the weight-gather sum (\S\ref{methods: prefetch}). Figures~\ref{fig:case-one-shardings} and~\ref{fig:case-two-shardings} show tensor shardings before and after each collective. Grey boxes distinguish stored weight shardings from the shardings after prefetching.

\begin{table*}[t]
\centering
\caption{Roofline terms per block for gpt-oss-synthetic-3 on $128\times32\times8$: the best \strategy plan ($X$: FSDP, $Y$: SP+EP, $Z$: TP) and \system's plan, weight prefetching on. Times are normalized so that the \strategy plan's layer time is 100; the binding roofline term of each block is in bold. Comm.\ names the activation collective and its axes; Gather the prefetched all-gather of the block's weight and its axes. The layer time is the larger of the block sum and the weight-gather sum (bold).}
\label{tab:case-one}
\scriptsize
\setlength{\tabcolsep}{2.2pt}
\begin{tabular}{@{}lrrp{2.0cm}rlrrp{2.0cm}rl@{}}
\toprule
 & \multicolumn{5}{c}{\strategy plan} & \multicolumn{5}{c}{\system} \\
\cmidrule(lr){2-6}\cmidrule(lr){7-11}
Block & Compute & HBM & Comm. & Block & Gather & Compute & HBM & Comm. & Block & Gather \\
\midrule
Query proj. & 3.07 & 0.30 & \raggedright \textbf{6.74} AG $(Z)$ & 6.74 & 2.11 AG $W_q$ $(X,Y)$ & \textbf{3.07} & 0.86 & -- & 3.07 & 11.24 AG $W_q$ $(X,Y,Z)$ \\
KV proj. & 1.54 & 0.23 & \raggedright \textbf{6.74} AG $(Z)$ & 6.74 & 1.05 AG $W_{kv}$ $(X,Y)$ & \textbf{1.54} & 0.44 & -- & 1.54 & 5.62 AG $W_{kv}$ $(X,Y,Z)$ \\
Logits & 2.05 & 2.47 & \raggedright \textbf{11.24} AG $(Y)$ & 11.24 & -- & 2.05 & 2.47 & \raggedright \textbf{11.24} AG $(Y)$ & 11.24 & -- \\
Attend & 2.05 & 2.47 & \raggedright \textbf{11.24} AG $(Y)$ & 11.24 & -- & 2.05 & 2.47 & \raggedright \textbf{11.24} AG $(Y)$ & 11.24 & -- \\
Output proj. & 3.07 & 0.30 & \raggedright \textbf{13.48} RS $(Z)$ & 13.48 & 2.11 AG $W_o$ $(X,Y)$ & \textbf{3.07} & 0.86 & -- & 3.07 & 11.24 AG $W_o$ $(X,Y,Z)$ \\
Dispatch & 0.00 & 0.00 & \raggedright \textbf{10.11} A2A $(Y)$ & 10.11 & -- & 0.00 & 0.00 & \raggedright \textbf{10.11} A2A $(Y)$ & 10.11 & -- \\
Up proj. & 1.38 & 0.38 & \raggedright \textbf{10.11} AG $(Z)$ & 10.11 & 5.06 AG $W_{\mathrm{gate}}, W_{\mathrm{up}}$ $(X)$ & \textbf{1.38} & 1.02 & -- & 1.38 & 20.22 AG $W_{\mathrm{gate}}, W_{\mathrm{up}}$ $(X,Z)$ \\
Down proj. & 0.69 & 0.31 & \raggedright \textbf{20.22} RS $(Z)$ & 20.22 & 2.53 AG $W_{\mathrm{down}}$ $(X)$ & \textbf{0.69} & 0.52 & -- & 0.69 & 10.11 AG $W_{\mathrm{down}}$ $(X,Z)$ \\
Collect & 0.00 & 0.00 & \raggedright \textbf{10.11} A2A $(Y)$ & 10.11 & -- & 0.00 & 0.00 & \raggedright \textbf{10.11} A2A $(Y)$ & 10.11 & -- \\
\midrule
Layer &  &  &  & \textbf{100.00} & 12.85 &  &  &  & 52.45 & \textbf{58.43} \\
\bottomrule
\end{tabular}
\end{table*}
\begin{table*}[t]
\centering
\caption{Roofline terms per block for gpt-oss-synthetic-4, each method's best design: the \strategy plan ($X$: FSDP, $Y$: TP, $Z$: SP+EP) on $512\times8\times8$ and \system's plan on $256\times16\times8$, weight prefetching on. Times are normalized so that the \strategy plan's layer time is 100; the binding roofline term of each block is in bold. Comm.\ names the activation collective and its axes; Gather the prefetched all-gather of the block's weight and its axes. The layer time is the larger of the block sum and the weight-gather sum (bold).}
\label{tab:case-two}
\scriptsize
\setlength{\tabcolsep}{2.2pt}
\begin{tabular}{@{}lrrp{2.0cm}rlrrp{2.0cm}rl@{}}
\toprule
 & \multicolumn{5}{c}{\strategy plan} & \multicolumn{5}{c}{\system} \\
\cmidrule(lr){2-6}\cmidrule(lr){7-11}
Block & Compute & HBM & Comm. & Block & Gather & Compute & HBM & Comm. & Block & Gather \\
\midrule
Query proj. & 4.78 & 0.41 & \raggedright \textbf{8.74} AG $(Y)$ & 8.74 & 3.28 AG $W_q$ $(X,Z)$ & \textbf{4.78} & 1.33 & -- & 4.78 & 17.49 AG $W_q$ $(X,Y,Z)$ \\
KV proj. & 2.39 & 0.31 & \raggedright \textbf{8.74} AG $(Y)$ & 8.74 & 1.64 AG $W_{kv}$ $(X,Z)$ & \textbf{2.39} & 0.68 & -- & 2.39 & 8.74 AG $W_{kv}$ $(X,Y,Z)$ \\
Logits & 2.73 & 3.02 & \raggedright \textbf{3.75} AG $(Z)$ & 3.75 & -- & 2.73 & 3.11 & \raggedright \textbf{7.49} AG $(Y)$ & 7.49 & -- \\
Attend & 2.73 & 3.02 & \raggedright \textbf{3.75} AG $(Z)$ & 3.75 & -- & 2.73 & 3.11 & \raggedright \textbf{7.49} AG $(Y)$, 3.75 A2A $(Z)$ & 7.49 & -- \\
Output proj. & 4.78 & 0.41 & \raggedright \textbf{17.49} RS $(Y)$ & 17.49 & 3.28 AG $W_o$ $(X,Z)$ & 4.78 & 0.41 & \raggedright \textbf{17.49} RS $(Z)$ & 17.49 & 3.28 AG $W_o$ $(X,Y)$ \\
Dispatch & 0.00 & 0.00 & \raggedright \textbf{3.28} A2A $(Z)$ & 3.28 & -- & 0.00 & 0.00 & \raggedright \textbf{13.11} A2A $(Y,Z)$ & 13.11 & -- \\
Up proj. & 2.09 & 1.81 & \raggedright \textbf{13.11} AG $(Y)$ & 13.11 & 61.20 AG $W_{\mathrm{gate}}, W_{\mathrm{up}}$ $(X)$ & \textbf{2.09} & 0.80 & -- & 2.09 & 30.60 AG $W_{\mathrm{gate}}, W_{\mathrm{up}}$ $(X)$ \\
Down proj. & 1.05 & 1.06 & \raggedright \textbf{26.23} RS $(Y)$ & 26.23 & 30.60 AG $W_{\mathrm{down}}$ $(X)$ & \textbf{1.05} & 0.42 & -- & 1.05 & 15.30 AG $W_{\mathrm{down}}$ $(X)$ \\
Collect & 0.00 & 0.00 & \raggedright \textbf{3.28} A2A $(Z)$ & 3.28 & -- & 0.00 & 0.00 & \raggedright \textbf{13.11} A2A $(Y,Z)$ & 13.11 & -- \\
\midrule
Layer &  &  &  & 88.37 & \textbf{100.00} &  &  &  & 69.01 & \textbf{75.41} \\
\bottomrule
\end{tabular}
\end{table*}

\textbf{Separating activation and weight sharding.}
In the \strategy plan, the query projection's input is sharded as $(B/X,\,T/Y,\,D/Z)$. An activation all-gather over $Z$ supplies the full model dimension before multiplication. The stored query weight, $(D/(X\cdot Y),\,H/Z,\,Q)$, is gathered over $X$ and $Y$ to $(D,\,H/Z,\,Q)$, so each chip holds only a subset of the heads.

\system uses the same stored query-weight sharding but shards the input as $(B/(X\cdot Z),\,T/Y,\,D)$. Each chip therefore holds fewer tokens, each with the full model dimension. Gathering the weight over $X$, $Y$, and $Z$ produces $(D,\,H,\,Q)$, so the projection runs without an activation collective. The key-value and output projections work the same way. The expert weights are gathered over $X$ and $Z$ and stay sharded by expert over $Y$. All five activation collectives over $Z$ disappear, at the cost of larger weight gathers.

In Table~\ref{tab:case-one}, the block-time sum falls from 100 to \N{caseOneBlocks} units, while the weight-gather sum rises from \N{caseOneStratGathers} to \N{caseOneGathers} units and now sets \system's predicted layer time. The remaining four blocks have identical costs in the two plans.

\paragraph{Experts sharded over two axes.}
The main difference between the two plans comes from how they shard the expert weights. The \strategy plan stores $W_{\mathrm{gate}}$ and $W_{\mathrm{up}}$ as $(E/Z,\,D/X,\,F/Y)$ and gathers them over $X$ to $(E/Z,\,D,\,F/Y)$. It stores $W_{\mathrm{down}}$ as $(E/Z,\,F/Y,\,D/X)$ and gathers it to $(E/Z,\,F/Y,\,D)$. With $E=256$ and $Y=Z=8$, each chip receives the weights of 32 experts, each split eight ways along its width, and each gathered weight is $1/64$ of its full size. The up projection also all-gathers its input over $Y$, and the down projection reduce-scatters its output over $Y$.

\system instead stores $W_{\mathrm{gate}}$ and $W_{\mathrm{up}}$ as $(E/(Y\cdot Z),\,D/X,\,F)$ and $W_{\mathrm{down}}$ as $(E/(Y\cdot Z),\,F/X,\,D)$. Since $E/(Y\cdot Z)=256/(16\cdot 8)=2$, gathering over $X$ gives each chip two whole experts. Each gathered weight is then $1/128$ of its full size, half the \strategy plan's volume. The dispatch all-to-all over $Y$ and $Z$ delivers the tokens as $(G/X,\,E/(Y\cdot Z),\,C,\,D)$, so neither expert projection needs an activation collective. The expert-weight gathers fall from \N{caseTwoStratMoE} to \N{caseTwoOursMoE} units of time.

\system pays for this in attention and in its all-to-alls. It shards the attention input as $(B/(X\cdot Z),\,T/Y,\,D)$ and gathers the query and key-value weights over all three axes. Because $W_o$ keeps its heads sharded over $Z$, an all-to-all over $Z$ reshards the attention output from batch to heads before the output projection: $(B/(X\cdot Z),\,T/Y,\,r,\,H_{kv},\,Q)$ becomes $(B/X,\,T/Y,\,r,\,H_{kv}/Z,\,Q)$. After the projection, a reduce-scatter over $Z$ restores batch sharding. The query and key-value weight gathers cost more than in the \strategy plan, as do the dispatch and collect all-to-alls. Table~\ref{tab:case-two} shows that the weight gathers still set the layer time of both plans and that the expert-weight saving outweighs the larger attention gathers.

\end{document}